\documentclass[11pt,reqno]{amsart}
\usepackage{amssymb,graphicx}
\usepackage[hidelinks]{hyperref}
\hypersetup{pdftitle={A mass threshold for radial conformal symmetry in a Clifford particle model},pdfauthor={Rosevaldo de Oliveira and Matheus Ferreira de Jesus}}
\newtheorem{theorem}{Theorem}
\newtheorem{proposition}[theorem]{Proposition}
\newtheorem*{lemma}{Lemma}
\newtheorem*{propK}{Proposition K}
\theoremstyle{remark}
\newtheorem*{remark}{Remark}
\newtheorem*{example}{Example}
\newcommand{\Cl}{\mathrm{Cl}(1,3)}
\newcommand{\gr}[2]{\langle #1\rangle_{#2}}
\newcommand{\sca}[1]{\langle #1\rangle_{0}}
\newcommand{\R}{\mathbb{R}}
\newcommand{\Hq}{\mathbb{H}}
\newcommand{\C}{\mathcal{C}}
\newcommand{\Or}{\mathcal{O}}
\newcommand{\HH}{\mathbb H^3}
\newcommand{\arx}[1]{\href{https://arxiv.org/abs/#1}{arXiv:#1}}
\newcommand{\doiurl}[1]{\href{https://doi.org/#1}{\nolinkurl{https://doi.org/#1}}}
\begin{document}
\raggedbottom
\title[Radial conformal symmetry in a Clifford particle model]{A mass threshold for radial conformal symmetry in a Clifford particle model}
\author[R.~de Oliveira]{Rosevaldo de Oliveira}
\author[M.~F.~de Jesus]{Matheus Ferreira de Jesus}
\thanks{\raggedright Departamento de F\'isica, Universidade Federal do Paran\'a, Curitiba, PR, Brazil.\newline Correspondence to Rosevaldo de Oliveira (\href{mailto:rosevaldo.oliveira@ufpr.br}{\mbox{rosevaldo.oliveira@ufpr.br}}). \href{https://orcid.org/0000-0002-8049-9301}{\mbox{ORCID 0000-0002-8049-9301}}.\newline Matheus Ferreira de Jesus can be reached at \href{mailto:matheusjesus@ufpr.br}{\mbox{matheusjesus@ufpr.br}}.}
\begin{abstract}
A relativistic particle with a Clifford-valued momentum can carry internal degrees of freedom that its Poincar\'e charges do not determine. We study the constraint $P^2=c$ in the real spacetime Clifford algebra, with $c$ real and the vector part of $P$ future timelike. We impose the equation in every grade by a real action with a multivector multiplier. At fixed mass $m>0$ and spin $s>0$, the reduced phase space is the product of a massive coadjoint orbit and the cotangent bundle of a planar domain. The bivector part of $P$ defines a squared radius on this domain. We prove that this observable belongs to a conformal triple generating a global Hamiltonian $\mathrm{PSL}(2,\mathbb R)$ action if and only if $m^2\ge c$. Below the threshold, the conformal brackets can still be realized after removing the critical locus of the squared radius. Every dilation field is nevertheless incomplete because one positive level has four connected components and every other positive level has two. For $c>0$ the squared mass has critical value $c$ and normal Hessian of index four.
\end{abstract}
\maketitle

\section{Introduction}
For a massive relativistic particle, the momentum and angular momentum specify a point of a Poincar\'e coadjoint orbit. What information do these charges leave undetermined when the momentum is a multivector? We answer this question for a real particle action subject to
\[
 P^2=c,\qquad P\in\Cl,\quad c\in\R .
\]
The product is the ordinary Clifford product. We require the nonscalar grades of $P^2$ to vanish. We take the vector part $p$ of $P$ to be future timelike and call $M=\sqrt{p^2}$ the mass.

Fix the mass $m>0$ and the magnitude $s>0$ of the Pauli--Lubanski spin. Besides the massive orbit, two canonical pairs survive reduction. Their configuration variables $(\alpha,t)$ range over the open set
\[
 D_{c,m}=\{(\alpha,t)\in\R^2:t^2-\alpha^2+c/m^2-1>0\}.
\]
This inequality has a direct meaning. If $B$ is the bivector part of $P$, then the quantity on the left is
\[
 e_1=\frac{\gr{B^2}{0}}{m^2}.
\]
In the rest frame of $p$, only the time--space components of $B$ survive. Thus $e_1$ measures their squared Euclidean length in units of $m^2$. Varying $e_1$ can leave all ten Poincar\'e charges unchanged.

\subsection{The question of global symmetry}
A squared radius is one of the three standard generators of conformal mechanics \cite{HN,Conformal,Gonera}. Each component of $D_{c,m}$ is diffeomorphic to a plane, so one could always introduce a positive radial coordinate on it. The Clifford grading already supplies a particular observable. Can we realize the conformal action with \emph{this} $e_1$ as a generator?

Our answer is affirmative exactly when $m^2\ge c$. Below this threshold $e_1$ has a positive critical value $\delta=c/m^2-1$. At a critical point the dilation equation $\{e_1,h\}=2e_1$ is impossible. Deleting the critical locus allows smooth solutions, but none generates a complete flow. Indeed, such a flow would identify every two positive levels of $e_1$. The punctured level at $\delta$ has four connected components, while every other positive level has two. The obstruction applies even when $h$ depends on the orbit variables.

\subsection{Relation to earlier work}
Pav\v{s}i\v{c} imposed the square-zero constraint in a polyvector particle model \cite[Eq.~(49)]{Pav}. The passage from (108) to (109) in that preprint discards the bivector and trivector parts. Proposition~\ref{prop:counter} exhibits solutions of the square equation with both parts nonzero. The corrected edition of the book \cite[Eqs.~(2.56), (2.90), (2.96) and (2.151)]{Book} discusses additional conditions and gives a particular solution. We distinguish the equation alone from these supplementary conditions.

A scalar mass condition on a multivector occurs in the work of Castro \cite{Castro} and Castro Perelman \cite{CP25}. The interval in Eq.~(1) of \cite{Castro} uses reversion. Equation~(18) there and Eq.~(26) in the April 2023 preprint of \cite{CP25} impose scalar conditions on the momentum. To impose all grades at once in a real action, we use a multivector multiplier. The question arose in the undergraduate thesis of M.~F.~de Jesus at the Universidade Federal do Paran\'a (2026, Sec.~6.2).

The transverse variables are closely related to vector models of spin \cite{Der,Review}. The massive orbit and its stabilizer are familiar from the orbit approach to relativistic particles \cite{RF,KGG,BJO,Oh}. We identify the additional cotangent factor and show how its global domain constrains the conformal symmetry. In particular, the change in the topology of the levels of $e_1$ distinguishes our problem from the choice of a chart on a fixed conformal orbit.

\subsection{Plan of the proof}
Section~\ref{sec:normal} uses the classical Pl\"ucker criterion \cite{EM} to describe the grade equations, then derives a timelike normal form. Section~\ref{sec:action} identifies the phase space and the spin. A single quadratic relation, \eqref{eq:massrel}, leads to the mass Hessian in Theorem~\ref{thm:morse}, the residual domain in Theorem~\ref{thm:reduction} and the symmetry threshold in Theorem~\ref{thm:radial}. Section~\ref{sec:zero} treats zero spin separately.

\section{The full constraint and its timelike normal form}\label{sec:normal}
We first separate the algebraic equation into grades. The factorization in Theorem~\ref{thm:normal} will then give global coordinates adapted to the mass.
\subsection{Conventions}
Let $\gamma_0,\dots,\gamma_3$ generate the real Clifford algebra $\Cl$, with $\gamma_\mu\gamma_\nu+\gamma_\nu\gamma_\mu=2\eta_{\mu\nu}$ and $\eta=\mathrm{diag}(1,-1,-1,-1)$. The pseudoscalar $I=\gamma_0\gamma_1\gamma_2\gamma_3$ satisfies $I^2=-1$. It commutes with even elements and anticommutes with odd ones. We write $\gr{A}{r}$ for the grade-$r$ projection. The scalar part satisfies $\sca{AB}=\sca{BA}$, so $(A,D)_0=\sca{AD}$ is symmetric. Its matrix on the orthonormal blade basis is diagonal with entries $\pm1$.

For a vector $v$ and a bivector $B$, we use
\[
 v\cdot B=\gr{vB}{1}=\tfrac12(vB-Bv),\qquad
 v\wedge B=\tfrac12(vB+Bv).
\]
We set $\epsilon^{0123}=-1$ and $\epsilon_{0123}=+1$. A rotor $R$ acts by $A\mapsto RAR^{-1}$ and represents a proper orthochronous Lorentz transformation.
We use $\omega=-d\theta$ on cotangent bundles, with $\{q_i,k_j\}=\delta_{ij}$ in canonical coordinates. All grades of $P$ are expressed in common momentum units, the grades of $X$ in reciprocal units, and the unit of action is set to one. The internal coordinates introduced below are dimensionless.

We write the decomposition of the momentum as
\begin{equation}\label{eq:Pdecomp}
P=\mu+p+B+I\pi+\chi I,\qquad B=\tfrac12 S^{\mu\nu}\gamma_\mu\gamma_\nu,
\end{equation}
with $\mu,\chi\in\R$ and $p,\pi$ vectors. Our $\chi$ denotes the pseudoscalar coefficient called $m$ in \cite[Eq.~(45) of the preprint]{Pav}. We reserve $m$ for a fixed value of the mass of $p$. The factor $1/2$ accounts for the two orders of each antisymmetric index pair.

\begin{lemma}[Grades of the square]
\begin{align}
\gr{P^2}{0}&=\mu^2+p^2+\gr{B^2}{0}+\pi^2-\chi^2,\label{eq:g0}\\
\tfrac12\gr{P^2}{1}&=\mu p+I(\pi\wedge B),\label{eq:g1}\\
\tfrac12\gr{P^2}{2}&=\mu B+\chi IB-I(p\wedge\pi),\label{eq:g2}\\
\tfrac12\gr{P^2}{3}&=\mu I\pi+p\wedge B,\label{eq:g3}\\
\gr{P^2}{4}&=2\mu\chi I+B\wedge B.\label{eq:g4}
\end{align}
\end{lemma}
\begin{proof}
In the expansion of $P^2$, the mixed products of $p,B,I\pi$ contribute $2p\wedge B$, $-2I(p\wedge\pi)$ and $2I(\pi\wedge B)$. The pseudoscalar anticommutes with the odd grades, and its cross term with $B$ is $2\chi IB$. Finally $(I\pi)^2=\pi^2$ and $B^2$ has only grades zero and four. Collecting the terms gives the identities.
\end{proof}

\begin{lemma}
If $p\neq0$ and $P^2$ is fixed by every rotor, then $P^2=c\in\R$.
\end{lemma}
\begin{proof}
An element fixed by all spatial rotations has no bivector part and its vector and trivector parts lie along $\gamma_0$ and $I\gamma_0$. Invariance under boosts forces these components to vanish. Hence $P^2=c+dI$. Since $[P,P^2]=0$, $d[P,I]=0$. If $d\neq0$ then $P$ commutes with $I$, so $P$ is even and $p=0$.
\end{proof}

\subsection{The Pl\"ucker description}
We record the correspondence explicitly to fix the signs and the two extra axes. The decomposition into grades depends on this choice.
Let $V=\R^{1,3}$, $E=V\oplus\R e_4\oplus\R e_5=\R^{1,5}$, with $e_4,e_5$ mutually orthogonal negative unit vectors perpendicular to $V$. We use the same symbol for a bivector and its image in the Clifford algebra of $E$. Since $\sca{[A,D]}=0$, we may represent the Lie quotient $\Cl/\R 1$ by the subspace $\mu=0$ and define
\[
 \Phi(P)=\Pi=B+p\wedge e_4+\pi\wedge e_5+\chi e_4\wedge e_5.
\]
Here and below statements about squares refer to these representatives.

\begin{propK}[Pl\"ucker equations]
With the commutator on both sides, $\Phi$ is a Lie algebra isomorphism onto $\Lambda^2 E\simeq\mathfrak{so}(1,5)$. For $\mu=0$,
\[
 P^2=c\ \Longleftrightarrow\
 \Pi\wedge\Pi=0\quad\text{and}\quad \sca{\Pi^2}=c .
\]
For $\Pi\ne0$ this describes a simple bivector $x\wedge y$ with
$c=(x\cdot y)^2-x^2y^2$.
\end{propK}
\begin{proof}
The even algebra of $E$ is generated by $v e_4$ for $v\in V$ and $e_5e_4$. These are Clifford generators for $V\oplus\R e_5$, since $e_4^2=-1$. The resulting surjection from its Clifford algebra is an isomorphism by dimension. Thus
\[
 ve_4\longmapsto v,\qquad e_5 e_4\longmapsto -I
\]
defines a surjective algebra homomorphism $\psi:\mathrm{Cl}^+(E)\to\Cl$, since $I$ anticommutes with $V$ and squares to $-1$. It sends $ve_5=(ve_4)(e_5e_4)$ to $Iv$, $e_4e_5$ to $I$, and fixes spacetime bivectors. Its restriction to $\Lambda^2 E$ is the linear inverse of $\Phi$. Bivectors are closed under commutators and act faithfully on $E$ by $x\mapsto[\Pi,x]$, giving the stated Lie algebra. This also realizes the familiar six-dimensional spin algebra in quaternionic matrices (cf.~\cite[p.~3 of the preprint]{Baez} and the proof of Theorem~\ref{thm:structure}).

Let $\omega_E=I e_4 e_5$ be the volume element of $E$. We have $\omega_E^2=1$ and $\psi(\omega_E)=I^2=-1$. Since $\Lambda^4 E=\omega_E\Lambda^2 E$, the restriction of $\psi$ to four-vectors is injective with zero scalar component. Hence
\[
 \begin{aligned}
 P^2=\psi(\Pi^2)&=\sca{\Pi^2}+\psi(\Pi\wedge\Pi)\\
 &=\sca{\Pi^2}-\Phi^{-1}\bigl(\omega_E(\Pi\wedge\Pi)\bigr).
 \end{aligned}
\]
This proves the equivalence. For the Pl\"ucker criterion \cite[Theorem~1(4) in the longer version]{EM}, put the bivector in linear Darboux form using an arbitrary change of basis, with no orthogonality requirement. Two nonzero disjoint blocks would contribute a nonzero coefficient to its exterior square. Squaring a single block $x\wedge y$ gives the Gram formula.
\end{proof}

In the spacetime splitting the four groups of Pl\"ucker equations can also be read off from
\[
\begin{aligned}
 \Pi\wedge\Pi={}&B\wedge B+2(p\wedge B)\wedge e_4+2(\pi\wedge B)\wedge e_5\\
 &{}+2(\chi B-p\wedge\pi)\wedge e_4\wedge e_5 .
\end{aligned}
\]
They correspond respectively to \eqref{eq:g4}, \eqref{eq:g3}, \eqref{eq:g1} and \eqref{eq:g2} at $\mu=0$.

There are fifteen quadratic components, with relations among them. The nonzero affine cone over $\mathrm{Gr}(2,6)$ has dimension $2(6-2)+1=9$. The classical Klein quadric concerns $\mathrm{Gr}(2,4)$. In our problem one must also eliminate $\mu$ and check the rank of the full square map, including at $c=0$.

\subsection{A timelike factorization}
\begin{theorem}[Timelike normal form]\label{thm:normal}
For $p^2=M^2>0$, $P^2=c\in\R$ holds precisely when
\begin{equation}\label{eq:normal}
\begin{aligned}
&\mu=0,\quad B=p\wedge b,\quad b\perp p,\quad \pi=\alpha p+\chi b,\\
&c=(M^2-\chi^2)(1+r^2)+M^2\alpha^2,\qquad r^2=-b^2 .
\end{aligned}
\end{equation}
The parameters are unique, with $b=(p\cdot B)/M^2$ and $\alpha=p\cdot\pi/M^2$.
\end{theorem}
\begin{proof}
The map $W_B(v)=I(v\wedge B)$ is skew-adjoint, since $u\cdot W_B(v)$ is alternating in $u,v$ by the volume form. Equations \eqref{eq:g1} and \eqref{eq:g3} give
\[
 W_B(\pi)=-\mu p,\qquad W_B(p)=\mu\pi.
\]
If $\mu\ne0$, skew-adjointness implies $p\cdot\pi=0$ and $\pi^2=p^2>0$, contradicting negative definiteness on $p^\perp$. Hence $\mu=0$. The condition $p\wedge B=0$ then gives $B=p\wedge b$ with $b$ as stated. By \eqref{eq:g2}, $p\wedge(\pi-\chi b)=0$, which fixes $\pi$ up to its component along $p$.

Now $\pi\wedge B=B\wedge B=0$, $B^2=-M^2b^2$ and $\pi^2=\alpha^2M^2+\chi^2b^2$. Equation \eqref{eq:g0} yields the last equality in \eqref{eq:normal}. These substitutions also prove sufficiency. Projection onto the individual grades gives uniqueness.
\end{proof}

In the notation of Proposition~K the factorization is
\begin{equation}\label{eq:xy}
 \Pi=x\wedge y,\qquad x=p-\chi e_5,\qquad y=b+e_4+\alpha e_5.
\end{equation}
The Gram determinant is $-c$, so the plane is Lorentzian, negative definite or degenerate according as $c$ is positive, negative or zero. For $c=0$ its radical is spanned by $x-(x\cdot y)y/y^2$, since $y^2<0$. In fact $x^2=-M^2\alpha^2/(1+r^2)$ on that level.

Pezzaglia \cite[Eqs.~(12b), (15), (16a) of the preprint]{Pezz} uses the scalar square $p^2-S^{\mu\nu}S_{\mu\nu}/(2\lambda^2)$ of a vector plus a scaled spin bivector. A purely spatial spin bivector in the rest frame raises $p^2$ at fixed scalar square. In our vector--bivector sector $\alpha=\chi=0$, the full equation requires $p\wedge B=0$. Thus $B=p\wedge b$ has only time--space components in that frame and $M^2=c/(1+r^2)$. Imposing $p\cdot B=0$ as well forces $B=0$. This comparison concerns the bivector in $P$. The spin of the action below comes from the Lorentz charges.

Write $u=p/M$ and let $L(u)$ be the pure boost taking $\gamma_0$ to $u$, smooth on the unit future hyperboloid $\HH$. Identify $\R^3$ with the rest space of $\gamma_0$. Set $b=L(u)\mathbf q$ and $t=\chi\sqrt{1+r^2}/M$. Then $r=|\mathbf q|$ and
\begin{equation}\label{eq:massrel}
 M^2(1+f)=c,\qquad f=|\mathbf q|^2+\alpha^2-t^2 .
\end{equation}

\begin{proposition}[A square-zero family]\label{prop:counter}
Let $M>0$, $h\neq0$, $U=\gamma_0+I$, and
\[
P_h=U(M+h\gamma_1)=M\gamma_0+h\gamma_0\gamma_1+hI\gamma_1+MI .
\]
Then $P_h^2=0$, with nonzero bivector part $h\gamma_0\gamma_1$ and nonzero trivector part $hI\gamma_1$. Hence the grade equations $\gr{P^2}{r}=0$ do not imply that the bivector and pseudovector parts vanish.
\end{proposition}
\begin{proof}
$U^2=\gamma_0^2+\gamma_0I+I\gamma_0+I^2=1+0-1=0$, and $\gamma_1$ anticommutes with both $\gamma_0$ and $I$, so $\gamma_1U=-U\gamma_1$. Therefore $P_h^2=U(M+h\gamma_1)U(M+h\gamma_1)=U^2(M-h\gamma_1)(M+h\gamma_1)=0$. In the normal form, $p=M\gamma_0$, $b=(h/M)\gamma_1$, $\alpha=0$, $\chi=M$.
\end{proof}
In the book's treatment the additional condition $S^{\mu\nu}p_\nu=0$ forces $b=0$ in \eqref{eq:normal}, since $S^{\mu\nu}p_\nu=-M^2 b^\mu$. Taking $\alpha=0$ as well gives the vector--pseudoscalar family. The example above violates the supplementary condition.

\section{A real action and the physical spin}\label{sec:action}
We now pass from the momentum manifold to a phase space. This step determines which variables enter the Poincar\'e charges. In particular, the bivector of the momentum alone cannot specify the spin.
Consider the real action with a multivector multiplier
\begin{equation}\label{eq:action}
\mathcal A[X,P,L]=\int d\tau\,\Bigl[(P,\dot X)_0-\tfrac12\,(L,P^2-c)_0\Bigr].
\end{equation}
Here $X,P,L$ vary in the real algebra $\Cl$. With $X$ fixed at the endpoints, stationarity gives
\[
 P^2=c,\qquad \dot P=0,\qquad \dot X=(PL+LP)/2.
\]
Specializing $L$ to a scalar after variation permits $\dot X=\lambda P$. Making that restriction before variation in \eqref{eq:action} would impose only $\gr{P^2}{0}=c$. In \cite[Eq.~(48)]{Pav} the action itself is polyvector-valued. Our symplectic conclusions concern \eqref{eq:action}.

Let $\C_c=\{P:\ P^2=c,\ p^2>0,\ p^0>0\}$ and $F(P)=P^2$.

\begin{theorem}[Phase space of the constrained action]\label{thm:structure}
The following statements hold for every real $c$.
\begin{enumerate}
\item $dF_P(Y)=PY+YP$ has real rank $8$ at every $P\in\C_c$. The set $\C_c$ is an embedded submanifold of dimension $8$ and $T_P\C_c=\ker dF_P$.
\item The quotient of the constraint surface by the flows of the constraints is $T^*\C_c$ with its canonical symplectic form.
\item The charges $T_A=(P,A)_0$ ($A$ a vector) and $Q_G=(P,[G,X])_0$ ($G$ a bivector) descend to $T^*\C_c$ and form an equivariant momentum map for the Poincar\'e group.
\item The reduced Hamiltonian vanishes.
\item $\C_c$ has two connected components (distinguished by $\mathrm{sgn}\,\chi$) if $c\le0$ and is connected if $c>0$.
\end{enumerate}
\end{theorem}
\begin{proof}
\emph{Smoothness.} Use the variables $(M,u,\mathbf q,\alpha,t)$, with $M>0$ and $u\in\HH$. The hypersurface $M^2(1+f)=c$ is regular since the derivatives in $\mathbf q,\alpha,t$ vanish simultaneously only at their common origin, where the $M$ derivative is $2M$. Before imposing the hypersurface equation, the reconstruction in Theorem~\ref{thm:normal} has a smooth left inverse on the entire nine-dimensional parameter domain. Extract the grades, then $M,u,b,\alpha,\chi$, and hence $\mathbf q,t$. The extraction formulas are smooth on the ambient future timelike sector. Thus reconstruction is an embedding of an eight-dimensional manifold.

\emph{Rank.} One can realize $\Cl$ as $\mathrm{Mat}_2(\Hq)$ by sending $\gamma_0$ to $\mathrm{diag}(1,-1)$ and the spatial generators to
$\left(\begin{smallmatrix}0&e_j\\e_j&0\end{smallmatrix}\right)$,
where $e_j$ are the three quaternionic units. The relations hold and the diagonal projectors from $\gamma_0$, together with products of spatial generators, generate all matrix entries. Both real dimensions are sixteen.

If $c=0$, choose $v$ with $Pv\ne0$. The vectors $Pv,v$ form a right quaternionic basis, as seen by applying $P$ to a linear relation. In this basis $P=N$ and
\[
 N=\begin{pmatrix}0&1\\0&0\end{pmatrix},\qquad
 NY+YN=\begin{pmatrix}d&a+e\\0&d\end{pmatrix}
 \quad\text{for } Y=\begin{pmatrix}a&b'\\d&e\end{pmatrix}.
\]
The two free quaternions give real rank eight.

If $c\ne0$, complexification gives $\mathrm{Mat}_4(\mathbb C)$. Every nonscalar blade anticommutes with some generator, chosen outside an odd blade or inside an even blade. Its trace is zero by conjugation. By $\mu=0$ we have $\mathrm{tr}\,P=0$. The two roots of $z^2-c$ are distinct, so $P$ is diagonalizable with eigenvalues $\pm\sqrt c$ of multiplicity two each. The anticommutator acts invertibly on the two diagonal blocks and vanishes on the two off-diagonal blocks. Its complex rank, hence the original real rank, is eight. In both cases $T_P\C_c\subseteq\ker dF_P$ is now equality by dimension.

\emph{Quotient and evolution.} All constraint functions Poisson-commute because they depend only on $P$. Their flows translate $X$ by $(PL+LP)/2$ at fixed $P$. Cyclicity makes $dF_P$ self-adjoint for $(\cdot,\cdot)_0$. Its image is therefore the annihilator of $T_P\C_c$ under that pairing. The vector bundle map
\[
 (X,P)\longmapsto(P,\ell_P),\qquad
 \ell_P(Y)=-(X,Y)_0\quad (Y\in T_P\C_c)
\]
is surjective and its fibres are precisely the constraint orbits. It pulls the tautological form back to $-(X,dP)_0=(P,dX)_0-d(P,X)_0$, proving the symplectic claim. Time evolution is a combination of these flows and induces the zero Hamiltonian on the quotient.

\emph{Momentum map.} The one-form $\theta_0=(P,dX)_0$ is invariant under
\[
 (X,P)\longmapsto(RXR^{-1}+A,RPR^{-1})
\]
for a constant rotor $R$ and vector $A$. Evaluating $\theta_0$ on infinitesimal generators gives $T_A$ and $Q_G$. Cartan's formula gives the Hamiltonian identity, and invariance gives equivariance for the full group. Indeed, $\theta_0$ on the generator $\xi$ at $gz$ equals $\theta_0$ on $\operatorname{Ad}_{g^{-1}}\xi$ at $z$. A constraint translation changes $Q_G$ by $\sca{G[L,P^2]}/2=0$ and leaves $T_A$ unchanged. The map thus descends equivariantly. In the cotangent description translations shift the covector by $-d(A\cdot p)$.

\emph{Components.} When $c\le0$ the two smooth choices
\[
 \chi=\pm\sqrt{M^2+(M^2\alpha^2-c)/(1+r^2)}
\]
never meet. Each defines a component with independent variables $M,u,\mathbf q,\alpha$. For $c>0$ the global chart below in Theorem~\ref{thm:morse} is connected.
\end{proof}

\begin{remark}[Ambient conjugacy classes]
For fixed $c$, the nonscalar solutions of $P^2=c$ in the whole algebra form one eight-dimensional $\mathrm{GL}(2,\Hq)$ conjugacy class. For $c>0$ the complementary idempotents $(1\pm P/\sqrt c)/2$ have quaternionic rank one, giving the diagonal form. For $c=0$ use $N$ above. For $c<0$, let $J=P/\sqrt{-c}$, so $J^2=-1$. Regard the right space $\Hq^2$ as a complex vector space using right multiplication by $i$. The complex-linear $J$ splits it into $Jv=vi$ and $Jv=-vi$ eigenspaces. Right multiplication by $j$ interchanges them antilinearly, so both have complex dimension two and the trace vanishes. A complex basis of the first eigenspace is a quaternionic basis of the whole space. In that basis $J=\mathrm{diag}(i,i)$, proving uniqueness up to conjugacy (see also \cite[Sec.~5 of the preprint]{HHA}). In all three cases $\mu=\mathrm{tr}(P)/4=0$. The same block calculations give rank eight for $Y\mapsto[Y,P]$. For $N$ the independent quaternionic entries are $d$ and $a-e$. Since $dF_P([Y,P])=[Y,P^2]=0$, the commutators span the tangent space. The timelike sector is open in this class and need not be invariant under the whole group.
\end{remark}

\subsection{The spin measured by the charges}
For $\mu<\nu$ set $J_{\mu\nu}=Q_{\gamma_\mu\gamma_\nu/2}$ and extend antisymmetrically. Define
\[
 W_N^\mu=\tfrac12\epsilon^{\mu\nu\rho\sigma}p_\nu J_{\rho\sigma},
 \qquad L(u)^{-1}W_N=(0,M\mathbf S),
 \qquad \sigma=|\mathbf S|.
\]
At $\mathbf q\ne0$, for $\mathbf v\perp\mathbf q$ vary the direction of $\mathbf q$ while keeping $M,u,\alpha,t$ and $r$ fixed. This defines a tangent vector $\delta_{\mathbf v}P$ and a unique $\mathbf k_\perp\in\mathbf q^\perp$ by
\[
 \mathbf k_\perp\cdot\mathbf v=-\sca{X\,\delta_{\mathbf v}P}.
\]
This angular derivative remains meaningful at $\chi=0$. A derivative in a general radial direction at fixed $M,\alpha,\chi$ need not be tangent.

For a rest rotation about $\boldsymbol\omega$ the base variation is $\boldsymbol\omega\times\mathbf q$. Its charge equals
$\boldsymbol\omega\cdot(\mathbf q\times\mathbf k_\perp)$.
Thus $\mathbf S=\mathbf q\times\mathbf k_\perp$. Every angular covector extends to $T_P^*\C_c$, so at fixed $P$ the spin ranges over $\mathbf q^\perp$. For $\mathbf q=0$ all rest rotations fix $P$ and all rotation charges vanish. In particular $W_N\cdot b=0$ throughout. The candidate spin vector formed solely from the grades of $P$, namely $I(p\wedge B)$, vanishes identically by \eqref{eq:normal}.

\begin{example}
For $P_h$ of Proposition~\ref{prop:counter} and $X=d_0\gamma_0\gamma_2$ one finds $J_{12}=-hd_0$, the other independent components zero, and $W_N^3=-Mhd_0$. Varying $d_0$ changes the spin at fixed $P_h$. Pezzaglia interprets the momentum conjugate to a bivector coordinate as spin in \emph{Polydimensional supersymmetric principles} (\arx{gr-qc/9909071}, 1999, Eq.~(25)). Such an identification for \eqref{eq:action} would require additional constraints.
\end{example}

\subsection{Transverse vector variables}
Let $Q$ denote the bundle of vectors orthogonal to future timelike momenta. When $c\le0$, each component of $\C_c$ has coordinates $(p,b,\alpha)$ with $(p,b)\in Q$. The cotangent bundle of each component factors as $T^*Q\times T^*\R_\alpha$. Write
\[
 \theta=-x\cdot dp-k\cdot db+\kappa\,d\alpha .
\]
Adding $\lambda(b,p)$ to $(x,k)$ changes the form by $-\lambda\,d(p\cdot b)$, which vanishes on $Q$. Choose the unique representative with $p\cdot k=0$. Evaluation on the Lorentz generators gives $J=p\wedge x+b\wedge k$ in the index convention above. Translations send $x$ to $x+A$. Thus the scalar pair is Poincar\'e invariant. The transverse pair corresponds to the kinematical variables in \cite[Sec.~IX.D, item 5 of the preprint]{Review}. The fixed-spin constraints of \cite[Eqs.~(7)--(8) of the preprint]{Der} and mass--spin relations in other variants impose additional restrictions.

\section{The mass as a Morse--Bott function}
The quadratic form $f=|\mathbf q|^2+\alpha^2-t^2$ in \eqref{eq:massrel} controls both the differential of $M$ and the topology of its levels. We first examine the critical set with no spin restriction.
\begin{theorem}[Critical mass]\label{thm:morse}
If $c>0$, $M$ is Morse--Bott with critical manifold
\[
 \Sigma_c=\{P=p:p^2=c,\ p^0>0\}\simeq\HH .
\]
The critical value is $\sqrt c$ and the index is four. If $c\le0$, $M$ is a submersion.
\end{theorem}
\begin{proof}
For $c>0$, equation \eqref{eq:massrel} gives a global chart
\[
 \C_c\simeq\HH\times\Omega,\qquad
 \Omega=\{(\mathbf q,\alpha,t):1+f>0\},\qquad M=\sqrt c(1+f)^{-1/2}.
\]
Reconstruction uses $p=Mu$, $b=L(u)\mathbf q$ and $\chi=Mt/\sqrt{1+|\mathbf q|^2}$. It is smooth at $\mathbf q=0$ and $t=0$. The set $\Omega$ is star-shaped since $1+\lambda^2f>0$ for $0\le\lambda\le1$. The differential of $M$ is a nowhere-zero multiple of $df$, which vanishes only at the internal origin. There the transverse Hessian in $(\mathbf q,\alpha,t)$ is
\[
 -\sqrt c\,\mathrm{diag}(1,1,1,1,-1).
\]
Its kernel in the full tangent space is precisely $T\Sigma_c$. The case $c\le0$ follows from the independent coordinate $M$ on each component in Theorem~\ref{thm:structure}.
\end{proof}

The critical set is a Lorentz orbit of momenta. It has dimension three, whereas a spinless massive coadjoint orbit also includes position variables. At the pure-vector shell the four transverse directions $\mathbf q,\alpha$ decrease the mass to second order, and $t$ increases it.

For any $c$ and $m>0$ set $\delta=c/m^2-1$. Equation \eqref{eq:massrel} gives
\[
 M^{-1}(m)=\HH\times N_\delta,\qquad
 N_\delta=\{(\mathbf q,\alpha,t):|\mathbf q|^2+\alpha^2-t^2=\delta\}.
\]
Here the level is taken on $\C_c$. For $\delta>0$ the four-vector $(\mathbf q,\alpha)$ has length $\sqrt{\delta+t^2}$, giving $S^3\times\R$. For $\delta<0$ either sign of $t$ gives a copy of $\R^4$. At $\delta=0$ the fibre is a cone. This classification uses the global equation, without any properness assumption on $M$.

\subsection{A geodesic interpretation of the index}
For $c>0$, Proposition~K gives an oriented Lorentzian two-plane with its scale fixed. Such planes parametrize oriented geodesics of the future unit hyperboloid $\mathbb H^5\subset E$ (see also \cite[Sec.~3.2 of the preprint]{AGK}). Explicitly, write $\Pi=\sqrt c\,U\wedge V_1$ with $U$ future unit timelike and $V_1$ a negative unit vector orthogonal to $U$. Then
\[
 \gamma(\tau)=U\cosh\tau+V_1\sinh\tau,\qquad
 \Pi=\sqrt c\,\gamma\wedge\dot\gamma.
\]
Changing the oriented orthonormal frame with the same time orientation translates $\tau$. Conversely the geodesic determines $\Pi$ by this formula. The conditions on $p$ select a proper open subset. For instance the plane of $\gamma_0,e_5$ gives $p=0$.

Put $h_i=-\gamma\cdot e_i$ for $i=4,5$. Each is the hyperbolic sine of the signed distance to the corresponding coordinate hyperplane. With the splitting and the distinguished $e_4$ fixed, mass is a function of the unparametrized geodesic given by
\begin{equation}\label{eq:geom}
 \frac{M^2}{c}=\dot h_4^2-h_4^2+(h_4\dot h_5-h_5\dot h_4)^2 .
\end{equation}
Indeed $e_4\cdot\Pi=p-\chi e_5$ by left contraction, while
$\chi/\sqrt c=h_4\dot h_5-h_5\dot h_4$. Squaring the contraction gives $M^2-\chi^2=c(\dot h_4^2-h_4^2)$. Both terms on the right of \eqref{eq:geom} are constant since $\ddot h_i=h_i$.

Writing $h_4=a\cosh\tau+b_0\sinh\tau$, the condition $|b_0|>|a|$ gives a unique transverse zero. It holds near each critical geodesic. Choose this crossing of
$\mathbb H^4=\mathbb H^5\cap e_4^\perp$. The point and direction there have the form
\[
 U=u\cosh d+e_5\sinh d,\qquad
 V_1=e_4\sqrt{1-|w|^2}+w,\qquad w\in T_U\mathbb H^4 ,
\]
where $u\in\HH$, $|w|^2=-w^2$ and $d$ is signed distance in $\mathbb H^4$ from $\HH$. These are smooth local coordinates since the crossing is transverse. At the crossing $h_4=0$ and \eqref{eq:geom} gives
\[
 M=\sqrt c\,\cosh d\,\sqrt{1-|w|^2}.
\]
The pure-vector shell consists of geodesics through $\HH$ directed along $e_4$. Moving the crossing off $\HH$ raises $M$ to second order. Tilting the direction in any of four independent directions lowers it. Thus the normal Hessian in $(d,w)$ is $\sqrt c\,\mathrm{diag}(1,-1,-1,-1,-1)$. This local check uses no crossing assumption in the global classification of Theorem~\ref{thm:morse}.

\section{Symplectic reduction at positive mass and spin}
The critical manifold of Theorem~\ref{thm:morse} lies at zero spin. For $s>0$ the mass reduction is regular even when $m^2=c$. Nevertheless, the number of components of the reduced space changes there. We determine the whole quotient to see how this can happen.

We use the proper orthochronous Poincar\'e group. Let $\Or^+_{m,s}$ denote its future coadjoint orbit of mass $m>0$ and spin $s>0$. Its stabilizer consists of time translations and rotations around the spin axis in a suitable rest frame \cite[p.~6 of the preprint]{KGG}. For the corresponding Lie algebra in dimension four see \cite[Eq.~(5.13) of the preprint]{BJO}. We take the joint level $M=m$, $\sigma=s$ on $T^*\C_c$ and divide by the flows of these two functions. We denote this quotient by $\mathcal R_{c;m,s}$. The Poincar\'e group still acts on it.

\begin{theorem}[Reduction by the Casimir flows]\label{thm:reduction}
For $m,s>0$ and $c\in\R$, put
\[
 D_{c,m}=\{(\alpha,t): t^2-\alpha^2+\delta>0\},\qquad \delta=c/m^2-1.
\]
The quotient is a smooth symplectic manifold of dimension twelve. There is a Poincar\'e-equivariant symplectomorphism
\[
 \mathcal R_{c;m,s}\simeq \Or^+_{m,s}\times T^*D_{c,m}
\]
with trivial action on the second factor. There is one component if $m^2<c$ and there are two if $m^2\ge c$. Each component of $D_{c,m}$ is diffeomorphic to $\R^2$.
\end{theorem}
\begin{proof}
We first remove the momentum conjugate to the mass. The spin flow then acts on the unit tangent bundle of a sphere. Finally we identify the resulting eight-dimensional factor by its Poincar\'e momentum map.
\emph{Mass.} Positive spin forces $r>0$. Write $n=b/r$ and let $U$ be the bundle of unit spacelike vectors orthogonal to $u\in\HH$. On this open region the momentum manifold is the product of $U$ with the open set
\[
 \{(M,\alpha,t):M>0,\quad t^2-\alpha^2+c/M^2-1>0\}.
\]
Indeed, the positive square root gives $r$ smoothly even at $t=0$. The flow of $M$ translates its conjugate variable, freely and properly. Restriction of covectors to the slice $M=m$ identifies the quotient with $T^*U\times T^*D_{c,m}$ and carries the reduced form to the canonical one. Lorentz transformations act only on $U$. Translations shift the fibres by $-m\,d(A\cdot u)$, leaving the residual factor fixed.

\emph{Spin.} The boost $L(u)$ trivializes $U$ as $\HH\times S^2$. In the induced cotangent coordinates write $\mathbf n=L(u)^{-1}n$ and identify its covector $\boldsymbol\eta$ with a tangent vector by the round metric. The little group at $u$ acts by rotations at fixed $u$, so its momentum is $\mathbf n\times\boldsymbol\eta$ and $\sigma=|\boldsymbol\eta|$. For $\sigma=s>0$ the Hamiltonian flow rotates the orthonormal pair $(\mathbf n,\boldsymbol\eta/s)$ at unit speed. It acts freely with period $2\pi$. The quotient map to $S^2_s$ sends the pair to $\mathbf S=\mathbf n\times\boldsymbol\eta$. For fixed $\mathbf S$, one can choose any unit $\mathbf n\perp\mathbf S$ and then $\boldsymbol\eta=\mathbf S\times\mathbf n$. Thus each fibre is exactly one circle, and local smooth choices of $\mathbf n$ give local sections. The induced rotation momentum map identifies the reduced form with the orbit form on the sphere, by evaluation on infinitesimal rotations.

\emph{Identification of the orbit.} The two functions $M,\sigma$ are invariant functions of the equivariant Poincar\'e momentum map. All charges descend through both quotients. Their restriction to $T^*\HH\times S^2_s$ determines the point of that factor. First, $p=mu$ determines $u$, and the rest rotations determine $\mathbf S$. For fixed $u$, the infinitesimal action of a transported rest boost on the base has a component in $T_u\HH$ and an infinitesimal rotation of $\mathbf n$ coming from the choice of boost. Its momentum is consequently
\[
 \xi(V_i(u))+\boldsymbol\omega_i(u)\cdot\mathbf S,\qquad i=1,2,3,
\]
where $\xi$ is the covector at $u$. The induced rotation comes from differentiating $L(gu)^{-1}gL(u)$ at the identity. Its contribution is constant on each circle. The $V_i(u)$ form a basis of $T_u\HH$, so the three equations recover $\xi$ smoothly.

The image is a nonempty invariant subset of a single orbit. To see the latter claim, move to rest, rotate the spin to a fixed direction, and use spatial translations to set all three boost charges to zero. Indeed, at rest a spatial translation sends $J_{0i}$ to $J_{0i}+mA_i$ with a lowered spatial index. This recovers the orbit description of \cite{KGG,BJO}. The induced map is therefore an equivariant diffeomorphism onto the orbit. Its symplectic form agrees with the Kirillov--Kostant--Souriau form on all fundamental vector fields by the equivariant momentum map identity. Transitivity makes these fields span the tangent spaces. The orbit has the familiar topology $\R^6\times S^2$ \cite[Eqs.~(3.17)--(3.18) of the preprint]{Oh}. The residual cotangent factor accounts for the remaining four dimensions.

\emph{Components.} For $\delta>0$ use global coordinates $t$ and $\operatorname{artanh}(\alpha/\sqrt{t^2+\delta})$. For $\delta\le0$ we have $t\ne0$. On each sign of $t$ use $r>0$ and $\alpha\in\R$, with $t=\pm\sqrt{r^2+\alpha^2-\delta}$.
\end{proof}

The momentum map for the ten Poincar\'e charges has fibre $T^*D_{c,m}$ at every point of its image. Varying only its covectors leaves the base fixed. Varying its base can change the polymomentum at the same charges. More precisely, $P$ itself need not descend through the spin flow, which rotates its internal direction. Its invariants $r,\alpha,t$ do descend. For example, at $c=0$ choose rest representatives with
\[
 p=m\gamma_0,\quad \mathbf q=r\mathbf e_1,\quad
 \mathbf k=(s/r)\mathbf e_2,\quad x=0,\quad\kappa=0 .
\]
Only $J_{12}=s$ is nonzero among the Lorentz charges, for every $r>0$ and every $\alpha$. The squared radius $r^2$ thus varies independently of the charges. This freedom motivates the question in the next section.

\section{A mass threshold for radial conformal symmetry}
\subsection{Why prescribe the radial generator?}
For a canonical vector pair, the squared length, the dilation and the squared conjugate momentum generate a rotation-invariant Poisson algebra. These are the quadratic generators of the $\mathfrak{sp}(2,\R)$ sector in the vector construction of \cite[Sec.~5 of the preprint]{BJO}. In the present model the following function is defined directly on the momentum manifold, before any canonical coordinates are chosen. Its restriction to $M=m$ is
\begin{equation}\label{eq:radial}
 e_1=\frac{\gr{B^2}{0}}{m^2}=-b^2=|\mathbf q|^2=r^2 .
\end{equation}
It descends to $\mathcal R_{c;m,s}$ because the mass flow fixes $P$ and the spin flow rotates the direction of $\mathbf q$ at fixed length.

There is little freedom in this choice if the observable is to measure the bivector alone at fixed $p$. In the rest frame, $B=m\gamma_0\mathbf q$. Every rotation-invariant homogeneous quadratic form in the three components of $\mathbf q$ is a constant multiple of $|\mathbf q|^2$. Indeed, rotations are transitive on the unit sphere, and homogeneity fixes the value at every radius. Lorentz covariance transports the same normalization along the future mass shell. Equation~\eqref{eq:radial} selects the dimensionless normalization. The spin also involves an angular covector.

\subsection{Dilation and integration}
We use the convention $X_H f=\{f,H\}$. A dilation for $e_1$ is a smooth function $h$ such that $\{e_1,h\}=2e_1$. We allow $h$ to depend on all the reduced variables.

\begin{theorem}[Radial threshold]\label{thm:radial}
Fix $m,s>0$. On each connected component of $\mathcal R_{c;m,s}$ the prescribed $e_1$ admits a dilation if and only if $m^2\ge c$. In that regime one can choose $h$ and $e_2$ so that
\begin{equation}\label{eq:brackets}
 \begin{aligned}
 \{e_1,h\}&=2e_1,& \{h,e_2\}&=2e_2,\\
 \{e_1,e_2\}&=4h,& e_1e_2-h^2&=s^2
 \end{aligned}
\end{equation}
and the three Hamiltonian fields generate a global Hamiltonian $\mathrm{PSL}(2,\R)$ action.

For $m^2<c$, let $K$ denote the inverse image of $(\alpha,t)=(0,0)$ under the projection to $D_{c,m}$. No dilation exists near any point of $K$. Smooth triples satisfying \eqref{eq:brackets} exist on $\mathcal R_{c;m,s}\setminus K$, but every such $X_h$ is incomplete there. Consequently no such triple on this complement integrates to a global action, even of the simply connected group with Lie algebra $\mathfrak{sl}(2,\R)$.
\end{theorem}
\begin{proof}
Since $e_1>0$, the dilation equation alone suffices to construct the triple on any open set. Indeed $e_2=(h^2+s^2)/e_1$ immediately gives the other two brackets and the Casimir in \eqref{eq:brackets}.

\emph{The critical locus.} By Theorem~\ref{thm:reduction}, $e_1=t^2-\alpha^2+\delta$ on the base of the residual cotangent bundle. Its only possible critical base point is $(0,0)$, present exactly for $\delta>0$. There $de_1=0$ but $e_1=\delta>0$. Thus $\{e_1,h\}=0$ for every smooth $h$, even one depending on the orbit variables. This excludes a dilation near every point of $K$, the full inverse image of this base point. The normal form at $\alpha=t=0$ gives $\chi=\pi=0$, $P=p+pb$ and $m^2r^2=c-m^2$. Conversely these representatives have the prescribed critical base point.

\emph{The global action.} If $\delta\le0$, let $p_r$ be the momentum conjugate to $r$ in the chart $(r,\alpha)$ on a fixed component. Set
\[
 h=rp_r,\qquad e_2=p_r^2+s^2/r^2 .
\]
The dilation is complete, with $(r,p_r)\mapsto(e^\tau r,e^{-\tau}p_r)$. To realize the classical action, use the upper half-plane coordinate of \cite[Eqs.~(6)--(8) of the preprint]{HN}. We take $\{r,p_r\}=1$, whereas those authors write $\{p,x\}=1$. With our convention,
\[
 z=\frac{h+is}{e_1}=\frac{p_r}{r}+\frac{is}{r^2}.
\]
This is a global coordinate on the radial factor, since $r=\sqrt{s/\mathrm{Im}\,z}$ and $p_r=r\,\mathrm{Re}\,z$. The bracket of its real and imaginary parts is $2(\mathrm{Im}\,z)^2/s$. With $X_H f=\{f,H\}$ we get
\[
 X_{e_1}z=-2,\qquad X_hz=-2z,\qquad X_{e_2}z=-2z^2.
\]
These are precisely the fundamental fields of the real fractional linear action on the upper half-plane. In fact the matrix
\[
 \begin{pmatrix}-b'&-2a'\\2c'&b'\end{pmatrix}
\]
induces $X_{a'e_1+b'h+c'e_2}$, since its infinitesimal action on $z$ is $-2(a'+b'z+c'z^2)$. The other factors are fixed. For this matrix $A$ set $\langle\mathcal J,A\rangle=H_A=a'e_1+b'h+c'e_2$. The brackets \eqref{eq:brackets} give $\{H_A,H_B\}=H_{[A,B]}$ without a central term. Thus $X_{H_A}H_B=-H_{[A,B]}$, the infinitesimal equivariance identity. Connectedness gives coadjoint equivariance of $\mathcal J$.

\emph{The punctured domain.} Suppose $\delta>0$. Remove only $K$, retaining the other points of the level $e_1=\delta$. Write $A,T$ for the momenta conjugate to $\alpha,t$. Then
\[
 h=e_1\,\frac{tT-\alpha A}{t^2+\alpha^2}
\]
works throughout the complement, since $\{e_1,tT-\alpha A\}=2(t^2+\alpha^2)$.

Now let $h$ be any dilation and let $\phi_\tau$ be its local flow. Then
\[
 e_1\circ\phi_\tau=e^{2\tau}e_1 .
\]
If $X_h$ were complete, $\phi_\tau$ would carry the level $e_1=a$ diffeomorphically onto $e_1=b$ for any $a,b>0$ by taking $\tau=\tfrac12\log(b/a)$. The topology of the levels rules this out.

Indeed, on the punctured base the critical level $e_1=\delta$ consists of the four open rays of $t=\pm\alpha$. Every other positive level consists of the two branches of $t^2-\alpha^2=e_1-\delta$ (Fig.~\ref{fig:levels}). The cotangent fibres and the massive orbit are connected, so the same counts hold on the reduced space. This proves incompleteness even for a dilation mixing the orbit and residual variables.

\begin{figure}[tbp]
\centering
\includegraphics[width=\linewidth]{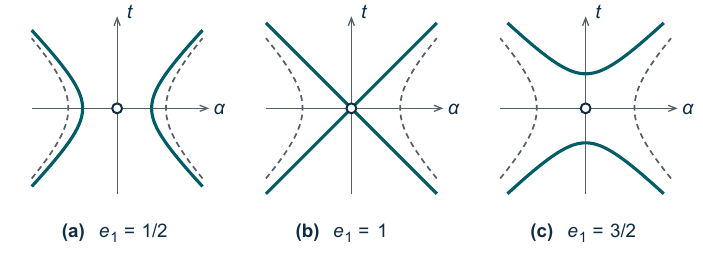}\par
\refstepcounter{figure}\label{fig:levels}
\smallskip
\begin{minipage}{\linewidth}\small
\textbf{Fig.~\thefigure}\quad Positive levels of $e_1=1+t^2-\alpha^2$ on the punctured base for $\delta=1$. The dashed curves bound $D_{c,m}$ and the open circle marks the deleted origin. The solid curves have two branches in \textbf{(a)} and \textbf{(c)} and four rays in \textbf{(b)}
\end{minipage}
\end{figure}

Every fundamental vector field of a global Lie group action is complete because its flow comes from a one-parameter subgroup. This gives the necessary direction of the Lie--Palais criterion \cite[Proposition~A.3 of the authors' version]{CFM}, attributed there to \cite{Palais}. It excludes a global action on the punctured domain.
\end{proof}

\begin{remark}[Completeness of the other two fields]
On the punctured domain $\mathcal R_{c;m,s}\setminus K$ with $\delta>0$, the field $X_{e_1}$ is complete since it translates cotangent fibres at fixed base. We have proved that $X_h$ is incomplete for every dilation. In fact $X_{e_2}$ is also incomplete for any triple in \eqref{eq:brackets}. To see this, set $z=(h+is)/e_1$ there. Even though $z$ need not be a global coordinate, the brackets give $X_{e_1}z=-2$ and $X_{e_2}z=-2z^2$. If both flows were complete, their time maps would induce all translations $z\mapsto z+u$ and all maps $z\mapsto z/(1+v z)$ with real $u,v$. These are the fractional linear transformations of the upper and lower unitriangular matrices $U(u),L(v)$. For $a>0$,
\[
 U(a-1)L(1)U(a^{-1}-1)L(-a)=\mathrm{diag}(a,a^{-1}).
\]
Applying the time maps from right to left, the corresponding composition of diffeomorphisms would send $z$ to $a^2z$ and $e_1=s/\mathrm{Im}\,z$ to $a^{-2}e_1$. For $a\ne1$ this contradicts the same component count.

\end{remark}

Deleting the entire level $e_1=\delta$ would change the argument. On each remaining component the range of $e_1$ would then be either $(0,\delta)$ or $(\delta,\infty)$. A dilation would leave this range in finite time in one time direction. Deleting only $K$ keeps the full range $(0,\infty)$, which is why the component count is needed.

In Gonera's description of conformal mechanics on coadjoint orbits, some singularities arise from the choice of chart \cite[Eq.~(50) and pp.~16--17 of the preprint]{Gonera}. For $\delta>0$ a change of coordinates preserving $e_1$ cannot change the number of components of its levels.

Our conventions agree with the positive elliptic orbit of conformal mechanics \cite[Eqs.~(2.9), (2.12)--(2.13) of the preprint]{Conformal}. With $\xi_0=(e_1+e_2)/4$, $\xi_1=(e_1-e_2)/4$ and $\xi_2=-h/2$, the invariant is $\xi_0^2-\xi_1^2-\xi_2^2=s^2/4$. Each component of the residual space is abstractly symplectomorphic to $T^*\R^2$ in either regime. The obstruction depends on retaining $e_1$. Before deleting $K$, the same critical point obstructs a dilation for every smooth $F(e_1)$ with $F(\delta)\ne0$.

\subsection{What happens at the fold}
When $\delta>0$ the projection $(\alpha,t)\mapsto(r,\alpha)$ has image $r>0$, $r^2+\alpha^2\ge\delta$. The target coordinates $(\alpha,r^2+\alpha^2-\delta)$ put it in the form $(\alpha,t)\mapsto(\alpha,t^2)$. There are two preimages outside the boundary arc and one on it. This count concerns the base. Pulling back $p_r\,dr+\kappa\,d\alpha$ gives $A\,d\alpha+T\,dt$ with
\[
 A=\kappa-\alpha p_r/r,\qquad T=t p_r/r .
\]
At $t=0$ every such covector has $T=0$, and $A$ alone cannot recover $p_r$. The fold thus admits no symplectic identification covering this projection. For instance, at $m=1$, $c=2$, take
\[
 P=\gamma_0+\gamma_0\gamma_1,\qquad X=\sqrt2\,aI-s\gamma_0\gamma_2 .
\]
Here $J_{12}=s$ and the other Lorentz charges vanish. Since $\partial_tP=(I+I\gamma_1)/\sqrt2$ at the indicated point, $T=-\sca{X\partial_tP}=a$ is arbitrary. The critical point of the radial observable is the point $\alpha=t=0$ on the arc. The other points of the arc are regular for $e_1$.

\section{Mass-preserving conjugations and the zero-spin quotient}\label{sec:zero}
\begin{remark}[Mass-preserving conjugations]
Conjugating $X,P,L$ by the same invertible Clifford element preserves the action by cyclicity. The whole group need not preserve the future timelike sector, as conjugating $\gamma_0$ by $\gamma_1$ illustrates. Infinitesimally, the scalar generator acts trivially and bivectors give the Lorentz action. Mixing grades can already change the ordinary four-momentum mass in the generalized transformations of Castro Perelman \cite[Sec.~2.2, Eqs.~(2.46)--(2.54)]{CP24}. There the mass-shell condition is scalar, and Eqs.~(2.5)--(2.6) use reversion. Here we ask which infinitesimal inner conjugations preserve the vector mass at \emph{every} point of a prescribed mass level inside the full equation $P^2=c$.

Let $G=(a+Id+\lambda I)/2$, where $a,d$ are constant vectors and $\lambda$ is real. Under $\delta_G P=[G,P]$,
\[
 \tfrac12\delta_G(M^2)=-M^2a\cdot b+\chi p\cdot d-\lambda\alpha M^2.
\]
For any $m>0$ and real $c$, vanishing of this expression on the whole mass level $M=m$ implies $a=d=0$ and $\lambda=0$. Adding a bivector to $G$ does not change the conclusion.

Projecting the commutator onto grade one gives $\delta_Gp=a\cdot B+\chi d-\lambda\pi$. Contract with $p$ and use $p\cdot(a\cdot B)=-M^2a\cdot b$. At fixed $m,c$ take $b=0$ and choose $\alpha\ne0$ large enough that $m^2(1+\alpha^2)>c$. Both signs of $\chi$ are available for every $p$ on the mass shell. Subtracting gives $p\cdot d=0$ for every such $p$, hence $d=0$. Adding gives $\lambda=0$. Now take an arbitrary $b\perp p$ and increase $|\alpha|$ if necessary to make $\chi$ real. It follows that $a\cdot b=0$ on every $p^\perp$, so $a=0$. Lorentz generators have zero mass variation.

Under Proposition~K the nine extra directions are the eight generators mixing $V$ with the two added axes and the rotation in their plane. The mass in \eqref{eq:geom} uses precisely this additional choice of axes.
\end{remark}

\subsection{The zero-spin stratum at regular mass}
At zero spin, $\sigma$ need not be smooth and the Hamiltonian vector field of $\sigma^2$ vanishes there. We first reduce by mass and then take the zero momentum quotient for internal rest rotations. We justify this second step by identifying the characteristic leaves separately on each smooth orbit type.

\begin{proposition}[Zero spin]\label{prop:zero}
For $\delta\ne0$ this reduction gives the stratified symplectic space
\[
 T^*\HH\times (T^*Z_\delta/\mathbb Z_2),\qquad
 Z_\delta=\{(z,\alpha,t):z^2+\alpha^2-t^2=\delta\}.
\]
The involution is the cotangent lift of $z\mapsto-z$. The two strata have dimensions ten and eight, including the external variables. The identification is independent of the rest frame on the zero momentum quotient.
\end{proposition}
\begin{proof}
At a regular level the mass flow translates by multiples of $dM$, the full conormal line to that level. Restriction to its tangent bundle therefore gives $T^*(\HH\times N_\delta)$ after passage to the quotient. A smooth choice of boosts gives the product coordinates. The internal action on $N_\delta$ rotates $\mathbf q$, with cotangent momentum $\mathbf j=\mathbf q\times\mathbf k$. Here $\mathbf k$ is the vector part of an ambient representative of the internal covector. Adding a conormal changes $\mathbf k$ by a multiple of $\mathbf q$ and leaves $\mathbf j$ unchanged.

Consider each component of $N_\delta$ with its induced Euclidean metric. It is a closed smooth submanifold and hence complete. The compact group $\mathrm{SO}(3)$ acts properly and isometrically. The section $\mathbf q=z\mathbf e_1$ is closed and meets every orbit orthogonally, since orbit directions have the form $(\boldsymbol\omega\times\mathbf q,0,0)$. Its intersection with each component is connected, as is seen by solving for $t$ when $\delta<0$ or using circles in $(z,\alpha)$ when $\delta>0$. The normalizer of the axis modulo its pointwise stabilizer has two elements. Thus Chen and Ou's polar cotangent reduction theorem applies \cite[pp.~3498--3500, Theorem~1.1]{CO} (Corollary~1.1 in their preprint). Appendix~A gives a direct proof for this representation. The resulting isomorphism is a homeomorphism inducing an isomorphism of the reduced smooth Poisson algebras, with generalized Weyl group $\mathbb Z_2$. The Weyl group is finite, so its zero momentum quotient is the ordinary finite quotient shown above. The reflection fixes $z=p_z=0$ in local cotangent coordinates. Away from this set the internal stratum has dimension four, and the fixed stratum has dimension two.

We check the characteristic leaves. Rest rotations give $\sigma=|\mathbf j|$ at every point, including $\mathbf q=0$. On $\mathbf j^{-1}(0)$ off the fixed locus, the stabilizer is $\mathrm{SO}(2)$. This part is a smooth six-dimensional submanifold of $T^*N_\delta$. For $\mathbf q\ne0$ the two angular covector components vanish. Near $\mathbf q=0$ use coordinates $(\mathbf q,\ell)$, solving for $\alpha$ or $t$ since $\delta\ne0$. In the induced cotangent chart, if $\mathbf k\ne0$, the condition is $\mathbf q\in\R\mathbf k$, again of codimension two. In particular, $z=0$, $p_z\ne0$ belongs to this orbit type. The momentum identity gives $\mathrm{rank}\,d\mathbf j=2$ there, the orbit dimension. Hence the tangent to this part is $\ker d\mathbf j$ and its symplectic orthogonal is the orbit tangent. The orbits lie in the level and are connected, so they are exactly the characteristic leaves.

In the latter chart the fixed part is $\mathbf q=\mathbf k=0$. It is the cotangent bundle of the curve $\alpha^2-t^2=\delta$, with its nondegenerate canonical form. Both characteristic leaves and orbits are points there. Thus the reduction agrees with the characteristic quotient stratum by stratum. The entire singular level need not be a smooth coisotropic submanifold.

A second choice of boosts changes the rest coordinates by a rotation $R(u)$. Differentiating $\mathbf q'=R(u)\mathbf q$ in the tautological form produces the extra external one-form
\[
 \mathbf k\cdot(R^{-1}dR\,\mathbf q)
 =\langle\mathbf j,R^{-1}dR\rangle ,
\]
where the last pairing uses the axial-vector identification. The external covector compensates by the negative of this form. On $\mathbf j=0$ the shift vanishes, and the remaining rotation is removed in the internal quotient. The same calculation applies on the fixed stratum.
\end{proof}

For $\delta=0$ away from the vertex each sheet is parametrized by $(\mathbf q,\alpha)\in\R^4\setminus\{0\}$. Apply the polar theorem on the complete Euclidean space $\R^4$ with the same rotation action and then restrict the isomorphism to the saturated open set over the punctured base. This gives the same formula with the vertex removed from $Z_0$ before taking its cotangent bundle.

\begin{remark}[The critical fibre]
At $c=m^2>0$, retaining the vertex makes the direct quotient by the mass flow non-Hausdorff. Fix $u$ and take $\mathbf q=0$, $\alpha=t=\varepsilon>0$. These base points have mass $m$ and satisfy
\[
 dM=-m\varepsilon(d\alpha-dt).
\]
The covectors zero and $d\alpha-dt$ over each such point lie on the same mass-flow orbit. Their limits over $\varepsilon=0$ are distinct fixed points of that flow because $dM=0$ there. The orbit relation is therefore not closed. Both covectors have spin zero and are fixed by internal rotations. This argument concerns the orbit-space topology of the specified quotient. The positive-spin reduction never reaches the vertex.
\end{remark}

\section{Discussion}
The same mass scale enters two different critical phenomena. On the momentum manifold, $M$ has a saddle at the pure-vector shell when $c>0$. There $B=0$, so the spin is zero. On the positive-spin quotient, the point $B=0$ is excluded. Instead, below the critical mass the squared radius has a saddle at $\alpha=t=0$ with $B\ne0$. Both statements follow from \eqref{eq:massrel}, applied first to $M$ and then to $r^2$ at fixed $m$.

The distinction has a consequence for conformal mechanics. A symplectomorphism can put each residual component in the form $T^*\R^2$, where a choice of positive radius is always possible. Retaining the radius measured by the Clifford momentum imposes the threshold in Theorem~\ref{thm:radial}. The obstruction survives deletion of the critical locus because a complete dilation would have to preserve the topology of the levels. For the square-zero model every $m>0$ lies in the regime of global symmetry.

Two questions remain. At zero spin and critical mass, which algebra of observables separates the physically distinguishable states at the vertex? At positive spin, how should one quantize the two residual canonical pairs while retaining the prescribed radial observable?

\section*{Appendix A. Direct verification of the polar quotient}

We verify the internal quotient of Proposition~\ref{prop:zero} for $\delta\ne0$. Put $N=N_\delta$ and $Z=Z_\delta$. Identify tangent and cotangent vectors using the induced Euclidean metric. A point of $\mathbf j^{-1}(0)$ has collinear $\mathbf q,\mathbf k$, including pairs with a zero member. One rotation sends both to the first axis. Any two axial representatives differ at most by simultaneous sign reversal, which a rotation realizes. Extending covectors by zero on the orthogonal complement of $TZ$ identifies $T^*Z$ with the fixed set of the axial rotation subgroup in $T^*N$. This closed inclusion induces a continuous bijection
\[
 T^*Z/\mathbb Z_2\longrightarrow\mathbf j^{-1}(0)/\mathrm{SO}(3).
\]
It is closed, since the saturation of a closed set by a compact group is closed. Hence it is a homeomorphism.

We next check the reduced smooth structure. Let $f$ be smooth on $T^*Z$ and invariant under the lifted reflection. Where $\mathbf q\ne0$, use the positive radial variable and its conjugate momentum, suppressing the angular variables and their momenta. This gives a smooth rotation-invariant extension in each radial chart.

Near $\mathbf q=0$, solve the equation of $N$ for $\alpha$ or $t$. Take a product chart with a ball about $\mathbf q=0$ and an interval for the remaining coordinate $\ell$. Denote the canonical momenta by $\mathbf k,p_\ell$. Suppress the parameters $\ell,p_\ell$ and write $f(z,w)=f(-z,-w)$ on the section, with $w=p_z$. For the uniform probability measure $\nu$ on $S^2$ and $D=z\partial_z+w\partial_w$, define
\[
 F(\mathbf q,\mathbf k)=\int_{S^2}[(1+D)f](n\cdot\mathbf q,n\cdot\mathbf k)\,d\nu(n).
\]
This is smooth by compactness and invariant by rotation. Since the first coordinate of $n$ is uniform on $[-1,1]$,
\[
 F(z\mathbf e_1,w\mathbf e_1)=\frac12\int_{-1}^{1}
 \frac{d}{du}\bigl(u f(uz,uw)\bigr)\,du=f(z,w).
\]
An invariant partition of unity on the base, obtained by averaging a partition subordinate to the invariant charts, glues the extensions. An invariant function vanishes on the section exactly when it vanishes on the entire zero level.

Finally, the Hamiltonian field of an invariant function is tangent to the fixed set of axial rotations by equivariance. The tautological form pulls back to the canonical one on $T^*Z$. Thus restriction preserves Poisson brackets and induces the asserted isomorphism of reduced smooth Poisson algebras. The stratum dimensions follow as in Proposition~\ref{prop:zero}.

\section*{Computational checks and methods}
The proofs are analytic. We checked the Clifford identities using blade products and an independent complex matrix representation. In the latter representation, the differential of the square map had real rank eight at all 241 sample points, which cover all three signs of $c$. The largest component error in the signed rest spin was below $1.1\times10^{-14}$. For Proposition~K, exact arithmetic checks all 105 distinct basis commutators and all 120 symmetric products including the diagonal. The supplementary programs also check the Hessians, the fold, the Poisson brackets, the fractional linear action, the factorization used in the completeness argument and the spherical extension on even monomials through degree twenty.

Claude and OpenAI Codex assisted with the development and checking of mathematical arguments, literature searches, drafting and revision of the manuscript, and the preparation of verification code.

\section*{Statements and Declarations}
\noindent\textbf{Author contributions.} Both authors contributed to all stages of the research and to drafting and revising the manuscript.

\noindent\textbf{Funding.} The authors received no funding for this research.

\noindent\textbf{Competing interests.} The authors declare no competing interests.

\noindent\textbf{Data and code availability.} The study uses no empirical data. Online Resource~1 contains the verification programs, test parameters, numerical output and the Python script used to draw Fig.~\ref{fig:levels} with ReportLab.

\end{document}